\documentclass[final,english]{bullsrsl}

\usepackage[utf8]{inputenc}

\usepackage[T1]{fontenc}
\usepackage{amssymb}
\usepackage{caption}
\usepackage{natbib} 

\usepackage{graphicx}
\usepackage{subcaption}
\usepackage{amsthm}
\usepackage{amsmath}

\begin{document}
\title{Thorium Abundances in Planet-Hosting Stars}



  \author[affil={1}, corresponding]{Anupma}{Choudhary}
  \author[affil={2}]{Pallavi}{Saraf} 
  \author[affil={3}]{C}{Swastik}
  \author[affil={1}]{B.\,S.}{Kushvah}
  \author[affil={4}]{Maheswar}{ Gopinathan}

\affiliation[1]{Indian Institute of Technology (Indian School of Mines), Dhanbad, 826004, India}
\affiliation[2]{Physical Research Laboratory, Ahmedabad, 380009, India }
\affiliation[3]{Dipartimento di Fisica, Universit\`a degli Studi di Milano, Via Celoria 16, 20133 Milano, Italy
}
\affiliation[4]{Indian Institute of Astrophysics, II Block, Koramangala, Bengaluru 560034, India}


\correspondance{22dr0020@iitism.ac.in}


\maketitle

\begin{abstract}
 To understand the formation and composition of planetary systems, it is essential to study the chemical abundance of heavy elements in their host stars, particularly thorium ($\mathrm{Th}$), a long-lived radioactive actinides and a major source of radiogenic heating that goverens the long-term evolution of planets. In this study, we have estimated $\mathrm{Th}$ abundances for planet-hosting stars from the HARPS-GTO planet search program \textbf{in} FGK dwarf stars through comprehensive spectral synthesis of $\mathrm{Th\,II}\ (4019.129\,\text{\AA})$ spectral line. We had performed continuum normalisation and radial velocity corrections to the high resolution spectra $(R \approx 115{,}000)$, and performed LTE spectral synthesis using TSFitPy and MARCS stellar atmosphere models. We find that with an increase in $[\mathrm{Fe}/\mathrm{H}]$, $[\mathrm{Th}/\mathrm{Fe}]$ decreases, which indicates that younger stars have lower $[\mathrm{Th}/\mathrm{Fe}]$ compared to older stars. We also find that giant-planet-hosting stars have lower $\mathrm{Th}$ abundance. This behaviour is consistent with the evolution of $\alpha$-elements, suggesting that thorium primarily traces Galactic chemical evolution rather than playing a significant role in rapid planetary core formation. This study provides new observational constraints on the evolution of $r$-process elements in the Galactic disk and highlights thorium as a complementary chemical tracer connecting stellar nucleosynthesis with planetary composition.
\end{abstract}





\section{Introduction}
Since the discovery of the first exoplanet, 51 Peg b, via the radial velocity method \citep{Mayor}, the field of exoplanets has grown rapidly. Large-scale radial velocity surveys and space-based missions have confirmed more than 6,000 exoplanets, spanning a wide range of masses, orbital periods, and system architectures \citep[e.g.,][]{santos2001metal, fischer2005planet, udry2007statistical,2018exha.book.....P,teske2024star}. The diversity of observed planetary systems, ranging from compact multi-planet architectures \citep{borucki2004kepler,koch2006kepler,borucki2017kepler,2025AJ....170..120C,2025AJ....169...13P} to widely separated giant planets \citep{2021ApJ...916L...2B,2023A&A...680A.114R,2024A&A...687A.257W,2026A&A...706A.312S}, suggests that planet formation takes place under a wide range of physical and chemical conditions. As the amount of data produced by space-based telescopes is increasing steadily, the focus of the field has shifted 
from detection statistics toward identifying the stellar and 
disk properties that regulate planet formation and long-term 
evolution \citep[e.g.,][]{teske2019metal,sharma2024chemical}.

Among these parameters, host-star metallicity emerged as a key 
observational diagnostic, with a strong correlation 
between giant-planet frequency and stellar $[\mathrm{Fe}/\mathrm{H}]$, 
providing empirical support for the core-accretion scenario
\citep{pollack1996formation,gonzalez1997stellar,santos2001metal,santos2004spectroscopic,fischer2005planet,mordasini2012extrasolar,2018AJ....156..221N,swastik2021host,2022AJ....164..181U,2023AJ....166...91S,2024AJ....167..270S,2024AJ....168....7B}. 
In core-acceleration theory, enhanced metallicity increases the solid surface density in the disk, facilitating rapid core formation and 
subsequent gas accretion. Since iron is commonly used as a proxy for overall metallicity, yet different elements originate from distinct nucleosynthetic processes and follow different Galactic chemical evolution pathways, it is necessary to study detailed chemical abundances for these stars.

The Detailed analyses of the chemical abundance ratios $[\mathrm{X}/\mathrm{Fe}]$ for planet-hosting stars have revealed systematic enhancements in $\alpha$-elements such as Mg, Si, S, Ca, and Ti, emphasizing the importance of element-by-element chemical characterisation beyond iron \citep{brugamyer2011silicon, adibekyan2012overabundance, hinkel2014stellar, brewer2016spectral, brewer2018spectral}. While $\alpha$-elements are formed from the core-collapse supernovae, heavier neutron-capture elements provide complementary constraints on Galactic chemical evolution. \cite{nimmo2020radiogenic} showed that r-process elements are produced in rare energetic events such as neutron-star mergers \citep{rosswog2014long,2025A&A...694A.180M}, leading to pronounced star-to-star scatter at fixed metallicity \citep{battistini2016origin, mena2019abundance}. This intrinsic dispersion reflects the spatial and temporal inhomogeneity of r-process enrichment and establishes r-process abundances as critical tracers of early, locally varying chemical enrichment.

Thorium is a crucial r-process element in this context. The dominant isotope, $^{232}\mathrm{Th}$, has a half-life of $14.05~\mathrm{Gyr}$
, comparable to the age of the Universe, allowing the abundances of thorium to preserve information about early enrichment of the r-process \citep{2001Natur.409..691C,botelho2019thorium,saraf2023decoding}. As the $\mathrm{Th\,II}$ line is highly blended with the nearby region, it is challenging to determine its abundnace reliably. It requires high-resolution spectra with a high signal-to-noise ratio and careful continuum normalisation to derive reliable thorium abundances. Previous abundance studies of heavy elements in planet-hosting stars have mostly focused on elements such as $\mathrm{Ba}, \mathrm{Eu}, \mathrm{Y}$, and $\mathrm{Nd}$, often concluding that many of the observed differences between stars with and without planets can be explained by Galactic chemical evolution and population effects \citep{adibekyan2012overabundance,van2016heavy,mena2018chemical}.  The main objective of this study is to conduct a comprehensive investigation of thorium in planet-hosting stars.

This work is organized as follows. In Section~\ref{ref:Observational Sample}, we describe the stellar sample, observations, and data preparation. Section~\ref{ref:Data Analysis} outlines the abundance analysis and spectral synthesis procedure. The results are presented and discussed in Section~\ref{ref:Results and Discussion}. Finally, Section~\ref{ref:conclusions} summarises our findings.

\section{Observational Sample}\label{ref:Observational Sample}

For this study, we used high-resolution spectra from the HARPS-GTO planet search program \citep{2003Msngr.114...20M, refId0,Mena_2010,santos2011harps}. The resolution of the HARPS instrument is $R \sim 115{,}000$  together with high signal-to-noise ratios, allowing accurate modelling of weak and blended spectral lines through line-by-line spectral synthesis, inducing precise stellar atmospheric abundances. The HARPS-GTO sample initially consists of 1,111 F, G, and K dwarf stars, from which only the planet-hosting stars were considered for this study. We have measured the abundance of thorium for the $\mathrm{Th\,II}$
 line at 4019.129 \,\AA, found in the blue spectral region, which is affected by nearby blends, including $\mathrm{Fe\,I}$, $\textit{i.e.}$, found at 4019.053 \,\AA, as well as contributions from Co, Ce, Nd, Mn, Cr, V, and Ni. Therefore, accurate modeling of this regime is required to detect the thorium line properly.

During data preprocessing and sample cleaning, we excluded stars whose $\mathrm{Nd\,II}$ absolute abundance was flagged as 9.99; this value indicates an undefined abundance due to weak blended spectral lines. After applying these selection criteria, the study was restricted to only confirmed planet-hosting stars within the original sample. From the original 1,111 stars, the final sample consists of 137 planet-hosting stars: 22 with Neptunian-mass planets, 98 with Jupiter-like planets, and the rest are undefined. By focusing exclusively on planet-hosting stars, we aim to investigate their chemical abundances to study planet formation and determine whether there are significant differences between small- and giant-planet-hosting stars.

\section{Data Analysis}\label{ref:Data Analysis}
\begin{figure*}[h]
    \centering
    \includegraphics[width=\textwidth]{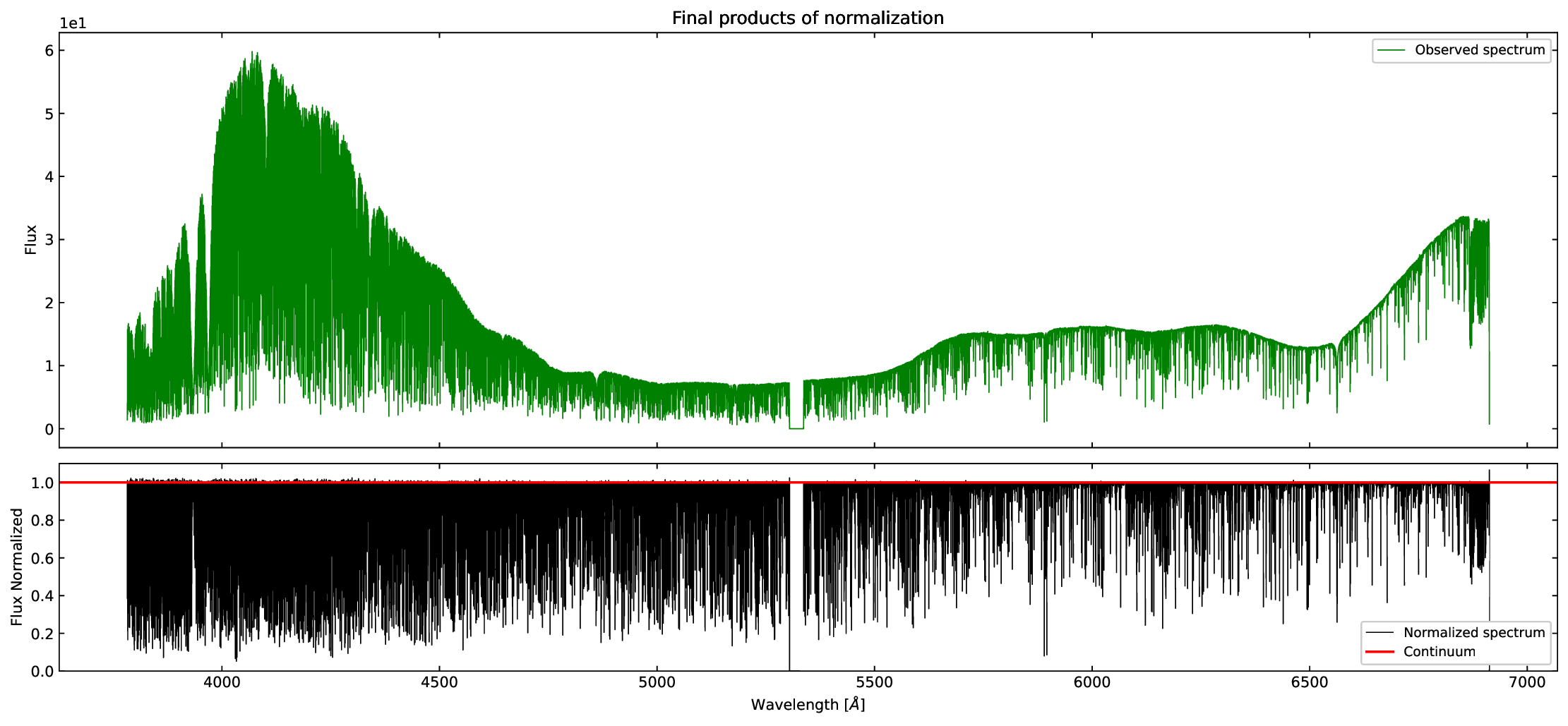}
    \caption{Final products of the normalisation for HD~16417. The top panel presents the original (non-normalised) spectrum, and the bottom panel shows the normalised spectrum, with the continuum level marked by the horizontal red line.}
    \label{fig:hd16417_norm}
\end{figure*}
For analysis purposes, each spectrum was first R.V. corrected. The spectra were then continuum-normalised using the \texttt{RASSINE} tool  \citep{2020A&A...640A..42C}. \texttt{RASSINE} determines the pseudo-continuum by identifying local maxima across the spectrum and constructing an upper envelope through an iterative process. The density of selected anchor points is controlled by a parameter that prevents overfitting in heavily blended region. The same normalisation was applied to all the rest of the stars to maintain internal consistency across the dataset.

In Figure~\ref{fig:hd16417_norm}, the upper panel shows the observed spectrum of HD 16417 over a wide wavelength range, while the lower panel shows the normalised spectrum with the derived continuum. The continuum follows the upper envelope smoothly and remains close to unity after normalisation. The absorption lines retain their natural depths and shapes, indicating that the normalisation procedure does not distort spectral features. 

Furthermore, for thorium abundance, we have used the \texttt{TSFitPy} framework \citep{2023A&A...669A..43G,2023MNRAS.525.3718S}, which was wrapped with \texttt{Turbospectrum} \citep{1998A&A...330.1109A,2012ascl.soft05004P} to compute synthetic spectra based on 1D MARCS stellar atmosphere models,   where the abundance was derived using local thermodynamic equilibrium (LTE) spectral synthesis. The analysis focused on the spectral region around 4019 \AA, which contains the $\mathrm{Th\,II}$ line at 4019.129 \,\AA\ and the nearby Fe I line at 4019.053 \,\AA. This region is highly blended with several blending species, such as V, Cr, Mn, Co, Ni, Ce, Nd, and molecular CH features. Therefore, full spectral synthesis is required rather than simple equivalent width measurements.
\begin{figure*}[!h]
    \centering
    
    \includegraphics[width=0.48\textwidth]{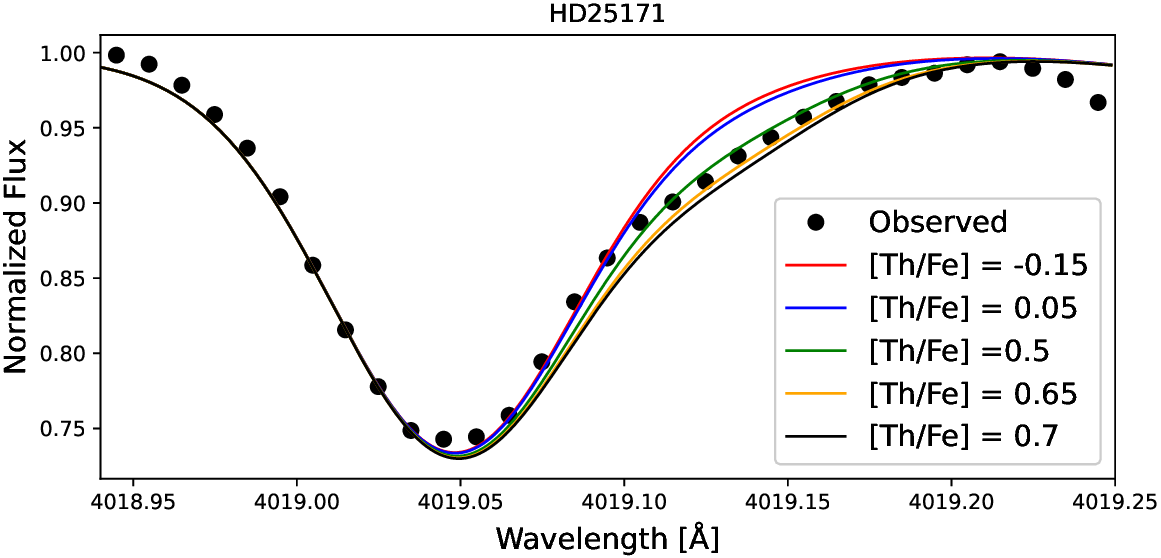}
    \hfill
    \includegraphics[width=0.48\textwidth]{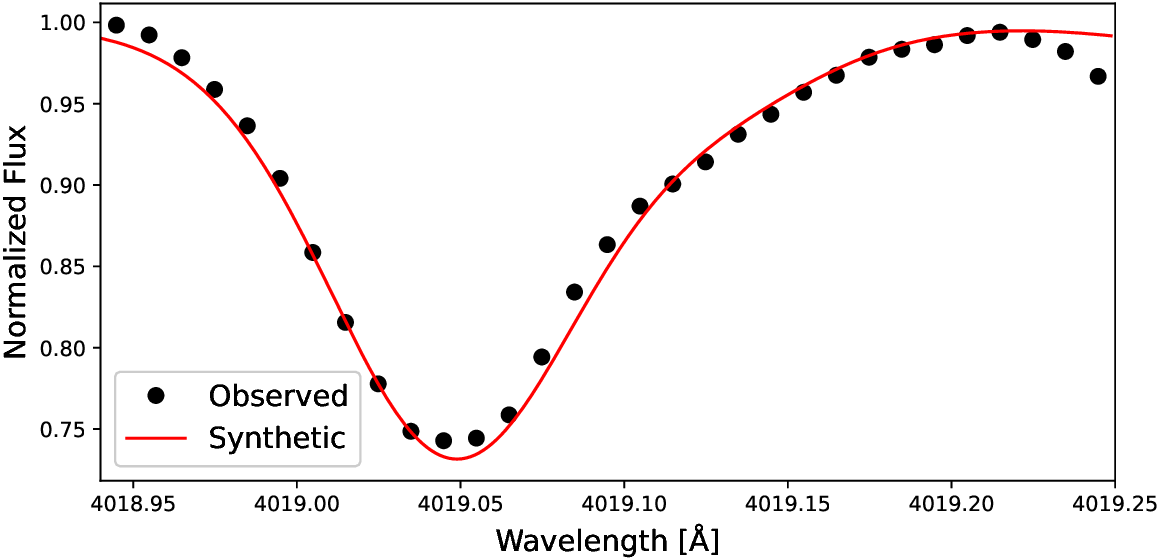}

    \vspace{0.5cm}

    \includegraphics[width=0.48\textwidth]{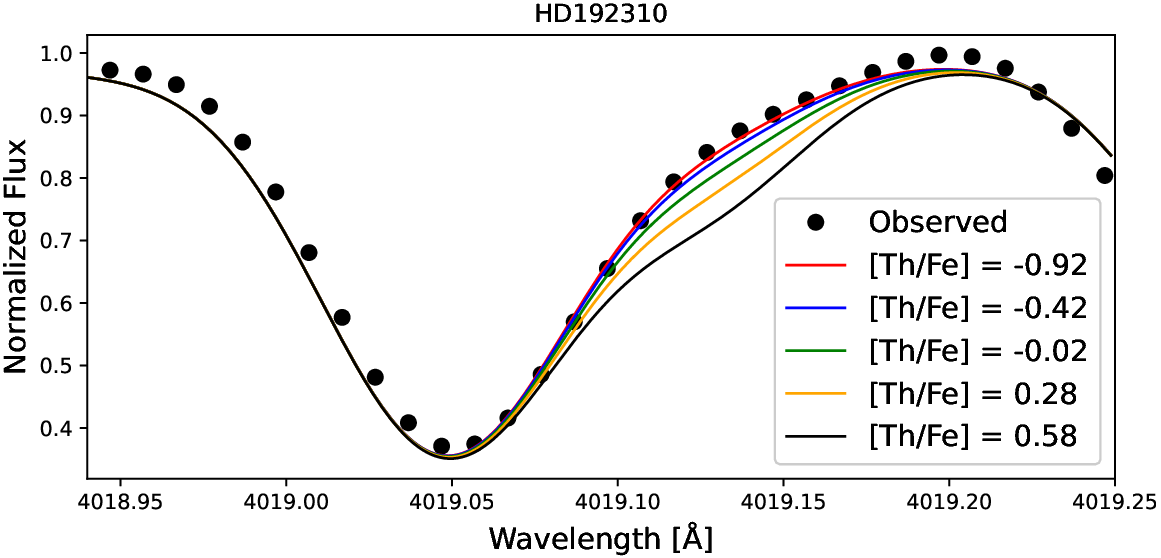}
    \hfill
    \includegraphics[width=0.48\textwidth]{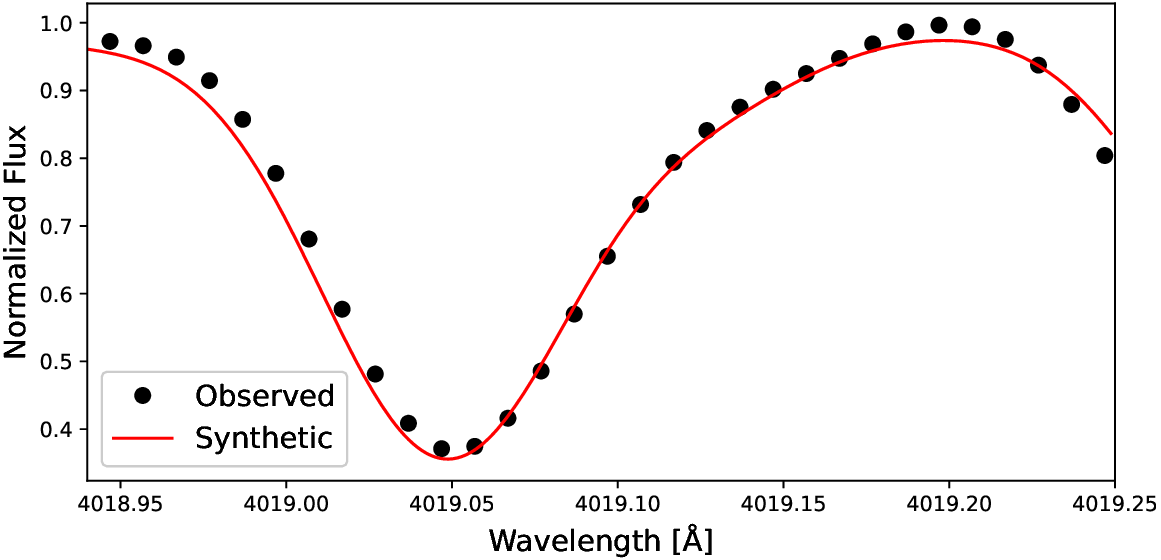}

    \caption{
    Spectral synthesis of the Th\,II 4019.129\,\AA\ line for two representative planet-hosting stars. The upper panels correspond to HD\,25171, while the lower panels correspond to HD\,192310. The left panels compare the observed spectrum with a grid of synthetic spectra computed for different $[\mathrm{Th}/\mathrm{Fe}]$ values, whereas the right panels show the best-fitting synthetic spectra.
    }
    \label{fig:hd16417_synthesis}
\end{figure*}

Figure~\ref{fig:hd16417_synthesis} presents the spectral synthesis of the Th\,II line for two representative planet-hosting stars, HD\,25171 ($T_{\mathrm{eff}} = 6763\,\mathrm{K}$) and HD\,192310 ($T_{\mathrm{eff}} = 5346\,\mathrm{K}$), demonstrating the quality of the spectral fits over a broad range of stellar temperatures. The left panel shows the observed spectrum together with synthetic spectra computed for different values of $[\mathrm{Th}/\mathrm{Fe}]$, illustrating how the strength of the Th II line at 4019.129 \AA\ changes with abundance of thorium. The best-fit value is obtained by minimising the $\chi^2$ difference between the observed and synthetic spectra, where the black dots represent the observed spectra and the red solid line represents the synthetic spectrum.

\section{Results and Discussion}\label{ref:Results and Discussion}
\begin{figure*}[t]
    \centering
    \includegraphics[width=\textwidth]{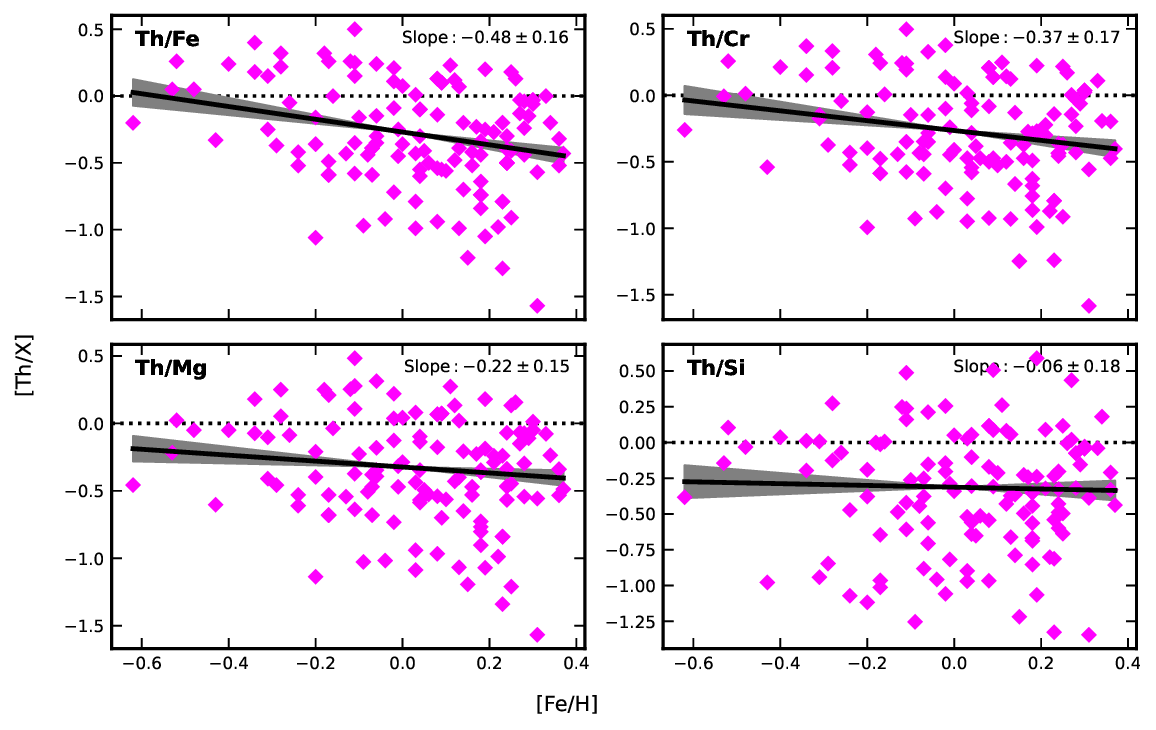}
    \caption{Abundance ratios [Th/X] as a function of metallicity [Fe/H] for $X = \{\mathrm{Fe}, \mathrm{Cr}, \mathrm{Mg}, \mathrm{Si}\}$. 
   The pink diamond points correspond to individual planet-hosting FGK stars, and the solid black line shows the best-fit trend obtained using Huber regression, while the shaded regions indicate the $1\sigma$ uncertainties. }
    \label{fig:thx_feh}
\end{figure*}
Thorium is a long-lived element produced mainly through r-process nucleosynthesis in rare, energetic events such as neutron-star mergers \citep{rosswog2014long,2025A&A...694A.180M}. Its abundance provides essential information about the chemical evolution of the Galaxy and contributes to the internal heat budget of rocky planets \citep{unterborn2015thorium, nimmo2020radiogenic}. Studying how thorium varies with metallicity and with major planet-forming elements can therefore help us understand both stellar chemical enrichment and potential implications for planet composition \citep{unterborn2015thorium, nimmo2020radiogenic}. We investigate the behaviour of thorium relative to both iron-peak and $\alpha$-elements as a function of metallicity. 

Since iron-peak elements, $\alpha$-elements, and r-process elements originate from distinct nucleosynthetic processes and evolve on different timescales, their abundance ratios provides valuable information of Galactic chemical evolution (GCE). Iron-peak elements such as Fe and Cr receive substantial contributions from delayed Type 1a supernovae, which originate from white dwars in binary systems at later stage of GCE. While $\alpha$-elements such as Mg and Si are produced rapidly by core-collapse (Type II) supernovae during the early phases of Galactic evolution. Thorium, in contrast, is synthesised mainly in r-process eventns such as neutron mergers. Therefore, comparing $[\mathrm{Th}/X]$ as a function of metallicity provides insight into the relative enrichment of these processes in the Galactic disk.

To analyse this, we investigate the behaviour of thorium relative to both iron-peak and $\alpha$-elements as a function of metallicity. We plot the abundance ratios $[\mathrm{Th}/X]$ against $[\mathrm{Fe}/\mathrm{H}]$, where X represents Fe, Cr, Mg, and Si, as shown in Figure~\ref{fig:thx_feh}. To quantify the metallicity dependence, we used the Huber regression estimator rather than ordinary least-squares. The plots show that the degree of slope varies from curve to curve. For $[\mathrm{Th}/\mathrm{Fe}]$, we obtain a slope of $-0.48 \pm 0.16$, indicating a statistically significant negative trend, with a p-value of 0.0025. A similar, though weaker, trend is found for $[\mathrm{Th}/\mathrm{Cr}]$, with a slope of $-0.37 \pm 0.17$, which is significant, corresponding to a p-value of 0.028. In contrast, $[\mathrm{Th}/\mathrm{Mg}]$ shows only a shallow slope of $-0.22 \pm 0.15$, which is not statistically significant (p-value of 0.144), while $[\mathrm{Th}/\mathrm{Si}]$ is consistent with no metallicity dependence, with a slope of $-0.06 \pm 0.18$ and a p-value of 0.735.

The negative trend of $[\mathrm{Th}/\mathrm{Fe}]$ with metallicity is consistent with  Galactic chemical evolution.  As the Galaxy evolves, the iron production increases through delayed Type Ia contributions, and the relative abundance of r-process elements such as thorium is expected to decline at higher metallicities due to the combined effects of progressive iron enrichment and radioactive decay. The similar behaviour was expected for  $[\mathrm{Th}/\mathrm{Cr}]$, which further supports this interpretation, since chromium closely tracks iron as an iron-peak element. In addition, the comparison with magnesium and silicon provides further insight. As both Mg and Si are $\alpha$-elements, primarily they are produced from core-collapse supernova. So, the weaker trend in $[\mathrm{Th}/\mathrm{Mg}]$ and the nearly flat trend in $[\mathrm{Th}/\mathrm{Si}]$ suggest that thorium is predominantly produced on a time scale similar to that of $\alpha$-elements formed in core-collapse (Type II) supernovae and also possible similar to Europium  \citep{swastik2022galactic}. This may indicate that the relative contributions of r-process events and core-collapse supernovae evolve differently over Galactic time.

\begin{figure*}[t]
    \centering
    \includegraphics[width=0.48\textwidth]{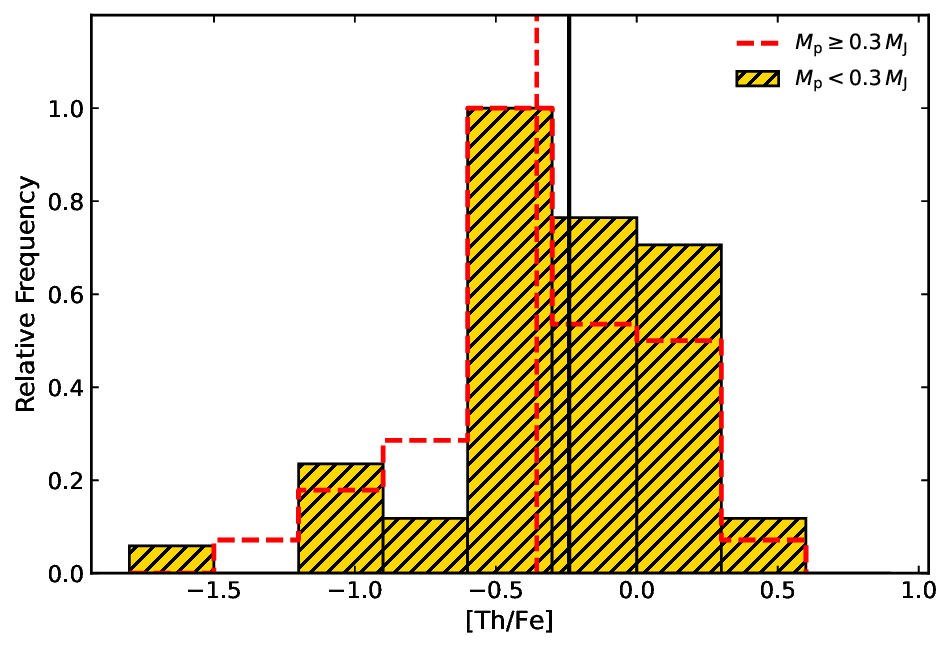}
    \hfill
    \includegraphics[width=0.48\textwidth]{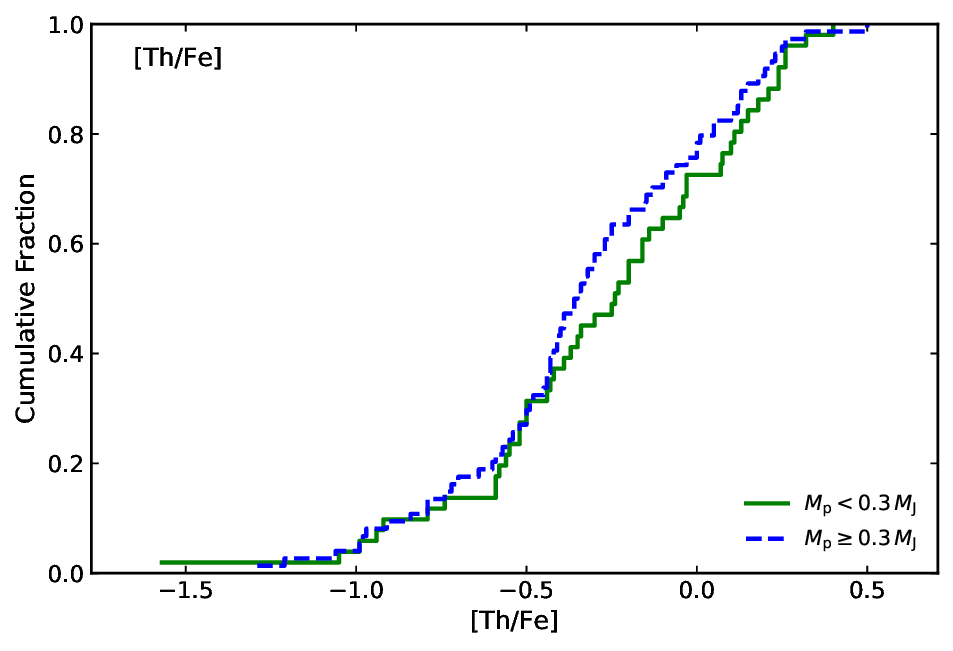}
    \caption{
    Left : Histogram plot of $[\mathrm{Th}/\mathrm{Fe}]$ for low-mass ($M_p < 0.3\,M_J$) and giant-planet ($M_p \geq 0.3\,M_J$) host stars. 
    Right: Cumulative distribution functions of $[\mathrm{Th}/\mathrm{Fe}]$ for low-mass and giant-planet host stars.
    }
    \label{fig:hist_cdf_thfe}
\end{figure*}

Notably, metallicity in the Galactic disk is statistically 
correlated with stellar age, such that Metal-rich stars are younger members of the thin disk, reflecting the evolution of iron enrichment in the interstellar medium over time. As thorium decays radioactively, and iron continues to 
accumulate from Type Ia supernovae, younger, metal-rich stars 
are expected to exhibit lower intrinsic $[\mathrm{Th}/\mathrm{Fe}]$ 
values. We find that giant-planet hosts in our sample exhibit systematically lower median $[\mathrm{Th}/\mathrm{Fe}]$ values as compared to low-mass planet hosts, i.e shown in Figure~\ref{fig:hist_cdf_thfe}, which presents the histogram and cumulative distribution functions of the two subsamples. The two populations largely overlap at $[\mathrm{Th}/\mathrm{Fe}] < -0.5$, whereas a clearer trend is observed at higher thorium abundances with enhanced value of $[\mathrm{Th}/\mathrm{Fe}]$ for low-mass planet hosts. This behaviour is consistent with the well-established preference of giant planets for metal-rich stars \citep{santos2004spectroscopic,fischer2005planet}, which are statistically associated with younger thin-disk populations. The observed offset therefore supports the interpretation that the reduced thorium abundance among giant-planet hosts reflects their metal-rich, younger stellar demographics.

In the context of planet formation, these results have implications for radiogenic heating on terrestrial planets. As thorium contributes to long-term internal heat budgets, the declining $[\mathrm{Th}/\mathrm{Fe}]$ trend with metallicity implies that stars formed at higher metallicities may have less thorium as compared to iron. However, we found that  stars hosting giant planets exhibit lower thorium abundances than stars hosting only low-mass planets, which indicates that they follow similar trends as $\alpha$-elements, i.e., $\mathrm{Mg}$ and $\mathrm{Si}$ in planet formation. This behaviour indicates that thorium is unlikely to be a primary driver of rapid core growth, which is instead more closely linked to iron-peak enrichment and the overall metallicity of the protoplanetary disk. If thorium played a role comparable to iron in setting core formation efficiency, giant planets would be expected to form efficiently across all epochs of Galactic chemical evolution. Overall, our analysis shows that thorium shows a clear metallicity dependence when normalised to iron-peak elements, while remaining comparatively stable relative to $\alpha$-elements.


\section{Conclusions}\label{ref:conclusions}
In this work, we have estimated the elemental abundance of thorium for planet-hosting FGK stars from the HARPS spectra. The spectra were continuum-normalised using the \texttt{RASSINE} software, and thorium abundances were determined through LTE spectral synthesis with the help of the \texttt{TSFitPy} framework, which interfaces with \texttt{Turbospectrum} and uses one-D MARCS stellar atmosphere models. The results are summarised as follows:
 \begin{itemize}
     \item We find that, with an increase in $[\mathrm{Fe}/\mathrm{H}]$, both $[\mathrm{Th}/\mathrm{Fe}]$ and $[\mathrm{Th}/\mathrm{Cr}]$ show negative trends, which shows that both iron peak elements and thorium element evolve on different timescales.
     
     \item In contrast, $[\mathrm{Th}/\mathrm{Mg}]$ it slightly decreases and $[\mathrm{Th}/\mathrm{Si}]$ nearly shows a flat line within uncertainties. This indicates that both thorium and  $\alpha$-elements change with metallicity at similar rates, keeping their ratio constant.

     \item Thorium is an r-process element produced mainly in rare events such as neutron-star mergers, is enriched on early Galactic timescales and therefore shows trends similar to $\alpha$-elements. In contrast, we observe a negative trend of thorium relative to iron, since iron-peak elements are formed through delayed Type Ia supernovae.

     \item We also find that giant-planet host stars have lower median $[\mathrm{Th}/\mathrm{Fe}]$ values than low-mass planet hosts, reflecting their preference for metal-rich, younger stellar populations.
 \end{itemize}

\begin{acknowledgments}
This work has made use of data from (a) the NASA Exoplanet Archive, which is run by the California Institute of Technology under an Exoplanet Exploration Program contract with NASA,  (b) the  GAIA space mission by the European Space Agency (ESA)  (the data was processed by the {\it Gaia} Data Processing and Analysis Consortium (DPAC), and funding for the DPAC has been provided by national institutions, in particular, the institutions participating in the {\it Gaia} Multilateral Agreement) and  (c) the exoplanet.eu database which compiles and organizes data from various sources, including ground-based and space-based telescopes. We are thankful to the Inter-University Centre for Astronomy and Astrophysics (IUCAA) in Pune, India, for providing access of campus research resources under the IUCAA Visiting Associateship program. We also thank the Indian Space Research Organisation (ISRO), Department of Space, Government of India, for financial support through the RESPOND project (No. ISRO/RES/3/1034/24-25). The work at PRL is supported by the Department of Space. S.C. is funded by the European Union (ERC, UNVEIL, 101076613). Views and opinions expressed are however those of the author(s) only and do not necessarily reflect those of the European Union or the European Research Council. Neither the European Union nor the granting authority can be held responsible for them. S.C. acknowledges financial contribution from PRIN-MUR 2022YP5ACE. This work uses Numpy \citep{2020Natur.585..357H}, Topcat \citep{2005ASPC..347...29T}, Astropy \citep{astropy:2013}, Scikit-learn \citep{scikit-learn}, Matplotlib \citep{4160265}, Scipy \citep{2020NatMe..17..261V}.
\end{acknowledgments}

\begin{furtherinformation}

\begin{orcids}

\orcid{0009-0004-6657-2260}{Anupma}{Choudhary}
\orcid{0009-0001-4813-0432}{Pallavi}{SARAF}
\orcid{0000-0003-1371-8890}{C.}{Swastik}
\orcid{0000-0001-9569-2297}{B.}{ S. Kushvah}
\orcid{0009-0007-0745-9147}{Maheswar}{Gopinathan}

\end{orcids}

\begin{authorcontributions}
Anupma Choudhary performed the analysis, and the manuscript was written under the supervision of the co-authors.
\end{authorcontributions}

\begin{conflictsofinterest}
The authors declare no conflict of interest.
\end{conflictsofinterest}

\end{furtherinformation}



%

\bibliographystyle{bullsrsl-en}

\bibliography{extra.bib}

\end{document}